\documentclass[journal]{IEEEtran}

\usepackage{latexsym}
\usepackage{graphicx}
\usepackage{amsfonts,amssymb,amsmath}
\usepackage{ctable} 
\usepackage{mathtools, cuted}
\usepackage{hyperref}
\usepackage[ruled,linesnumbered,noend]{algorithm2e}
\usepackage[T1]{fontenc}
\usepackage{cite}
\usepackage{subcaption}
\usepackage{comment}
\usepackage{diagbox}
\usepackage{caption}
\usepackage{amsthm}
\usepackage{overpic}
\usepackage{steinmetz}
\usepackage{array}
\usepackage{url}
\usepackage{color}

\usepackage{algorithmicx}
\usepackage{algcompatible}

\usepackage{xcolor}
\usepackage{soul}

\usepackage{linegoal}

\theoremstyle{plain}

\newtheorem{lemma}{Lemma}

\newtheorem{proposition}{Proposition}

\SetCommentSty{mycommfont}

\IEEEoverridecommandlockouts

\begin{document}
\bstctlcite{BSTcontrol}
\title{An Analytical Framework for Doppler Compensation in OFDM LEO Satellite Communications}

\author{Parisa Ramezani, Seongjoon Kang, Ki Won Sung, 
Vitaly Petrov, \textit{Member, IEEE,} \\ 
and Emil Bj\"ornson, \textit{Fellow, IEEE}
\thanks{The Earth and satellite icons used in Fig.~\ref{fig:system} 
were generated using Google Gemini and were subsequently edited 
and incorporated by the authors into the system model illustration.
E.~Bj\"ornson is funded by the SSF research center SMART-6GSAT 
(Sustainable Mobile Autonomous and Resilient 6G SatCom), 
reg.nr. CSG23-0001.
The work by S.~Kang, K.~W.~Sung, P.~Ramezani, and V.~Petrov 
has been supported in part by the Vinnova 6GSTAR project, Sweden.}
\thanks{Parisa Ramezani is with the School of Electrical, 
Mechanical and Biomedical Engineering, University of Technology 
Sydney, 2007 Sydney, Australia (parisa.ramezani@uts.edu.au). 
Seongjoon Kang, Ki Won Sung, Vitaly Petrov, and Emil Bj\"ornson 
are with the Department of Communication Systems, KTH Royal 
Institute of Technology, 100 44 Stockholm, Sweden 
(email, skang, sungkw, vitalyp, emilbjo@kth.se).}
}

\maketitle
\begin{abstract}
Doppler shift is a major impairment in low Earth orbit (LEO) satellite communications, particularly in orthogonal frequency division multiplexing (OFDM) systems, where it disrupts subcarrier orthogonality and induces inter-carrier interference (ICI). While existing works either assume ideal Doppler compensation  or develop Doppler estimation and compensation techniques,  this paper investigates when compensation is necessary and  how frequently the Doppler estimate should be updated. We derive a tractable lower bound on the per-subcarrier signal-to-interference-plus-noise ratio (SINR) and obtain a closed-form approximation of the maximum tolerable uncompensated Doppler shift for a target SINR. Using a geometry-based Doppler model, we identify the Doppler-safe elevation angle region and the fraction of a satellite pass over which compensation can be safely omitted. When compensation is required, we derive a closed-form  sufficient interval for updating the Doppler estimate  based on a residual Doppler constraint.
We further extend the analysis to constellation design by deriving a lower bound on the number of satellites per orbital plane required for continuous Doppler-safe operation through inter-satellite handovers. The proposed framework provides insights into the impact of system, orbital, and pass-geometry parameters on Doppler compensation requirements and constellation design.
\end{abstract}


 \section{Introduction}
Future sixth-generation (6G) and beyond wireless networks are expected to provide ubiquitous connectivity across land, sea, air, and space. The geographic coverage of terrestrial communication infrastructure is inherently limited, and its deployment in remote, rural, maritime, and other underserved regions is often economically or technically infeasible, leading to a serious digital divide \cite{Liu2021LEO,Lin2021On}. Low Earth orbit (LEO) satellite systems, as a key component of non-terrestrial networks (NTNs), are expected to play an important role in closing this gap \cite{Ramezani2023Toward}.
By complementing terrestrial networks, LEO satellite constellations can extend broadband connectivity beyond conventional cellular coverage and improve service availability and resilience in remote regions and during disruptions to ground infrastructure \cite{Lin2021On,Zhang2026Distributed}. Compared with higher-orbit satellite systems, LEO satellites provide lower latency and propagation loss due to their lower orbital altitude. Their typically smaller and more standardized platforms can also enable lower production and launch costs \cite{Wang2026Multi}. While the satellite's available power is limited, it can be sustainably generated using solar panels.
These unique characteristics of LEO satellites make them ideal candidates for supporting diverse applications such as remote education and healthcare, smart agriculture, industrial and maritime connectivity, transportation, emergency communications, and massive Internet-of-Things services \cite{Liu2021LEO}.

A major challenge in LEO satellite communications is the large Doppler shift experienced at ground terminals, which arises from the higher orbital velocity of LEO satellites. Doppler is particularly detrimental to orthogonal frequency division multiplexing (OFDM)-based satellite communications as the resulting frequency offset disrupts the orthogonality among subcarriers, causing signal leakage between them in the form of inter-carrier interference (ICI), thereby degrading the received signal quality.
\vspace{-3mm}
\subsection{Related Work}

The existing satellite communications literature mainly treats Doppler in two ways. Some works assume ideal Doppler compensation, neglecting its impact in their analysis \cite{you2020massive,Li2022Downlink,Meng2024Max,Wang2025Multiple,Ramezani2026Joint}, whereas others investigate methods for estimating and compensating it \cite{Yaseen2024A,Yeh2024Efficient,deSouza2024Doppler,Amine2024Hybrid,Rehman2026Coarse, Ling2026Enhanced}.

The massive multiple-input multiple-output (MIMO) transmission frameworks in \cite{you2020massive}  and \cite{Li2022Downlink} develop uplink and downlink precoding schemes after applying Doppler compensation at the user terminals. Similarly, the robust multibeam beamforming design in \cite{Meng2024Max} assumes perfect frequency synchronization.
The cooperative communication and sensing framework in \cite{Wang2025Multiple} and the distributed multi-satellite MIMO transmission scheme in \cite{Ramezani2026Joint} also abstract away the Doppler effect through synchronization and compensation to focus on beamforming, waveform, and transceiver design. 

Among the works addressing Doppler estimation and compensation, \cite{Yaseen2024A}
proposes an orbital prediction-based Doppler compensation technique for massive MIMO LEO communications, where Doppler prediction and appropriate OFDM subcarrier selection are used to transform the channel from fast-fading and frequency-selective to approximately slow-fading and flat-fading. The work in \cite{Yeh2024Efficient} proposes a three-stage Doppler estimation and compensation method for downlink OFDM LEO communication systems, combining a phase-differential extended Kalman filter, a repetition training sequence, and cyclic prefix-based fine estimation to handle wide-range Doppler shifts with low complexity.  In \cite{deSouza2024Doppler}, the authors propose configuring a reconfigurable intelligent surface to compensate for the Doppler-induced frequency shift in high-mobility OFDM systems while largely preserving the achievable rate. 
Reference \cite{Amine2024Hybrid} develops a hybrid software--hardware solution that estimates Doppler from satellite ephemeris data and applies real-time frequency compensation at an S-band ground station. 
The authors in \cite{Rehman2026Coarse} propose a two-stage Doppler compensation framework for OFDM-based very low Earth orbit (VLEO) communications, where a dual-head temporal convolutional network jointly estimates the integer and fractional carrier frequency offsets, followed by cyclic prefix-aided tracking and compensation of the residual offset. 
In addition, \cite{Ling2026Enhanced} develops a continuous-phase modulation spread-spectrum scheme for LEO constellations, together with frequency estimation and phase pre-compensation to enable robust noncoherent detection under severe Doppler shifts.

Beyond these two lines of work, another body of literature focuses on characterizing the Doppler shift and its impact. The authors in \cite{Ali1998Doppler} use spherical geometry to derive expressions for the Doppler shift and the satellite visibility duration as functions of the maximum elevation angle of a pass, and \cite{Al-Hourani2024Doppler} uses stochastic geometry to characterize the distribution of the maximum Doppler shift over a pass when satellites are randomly placed around the Earth. The work in \cite{Tanash2026Statistical} derives closed-form statistical distributions of the Doppler magnitude and of the differential Doppler among users within a spherical-cap cell, i.e., the residual Doppler remaining after reference-point compensation. In \cite{Kang2026SubTHz}, the joint effect of Doppler-induced ICI, desired-signal power loss, and accumulated phase offset, alongside multipath-induced inter-symbol interference (ISI), is analyzed for OFDM-based sub-THz LEO links. 

Despite their different objectives, the studies assuming ideal Doppler compensation and those developing estimation and correction techniques are both motivated by the assumption that Doppler compensation is necessary. Nevertheless, compensation may incur pilot and signaling overhead, processing complexity, energy consumption, and reliance on user location or ephemeris information. Consequently, applying compensation throughout the entire satellite pass or frequently updating the Doppler estimate may lead to unnecessary resource expenditure. The characterization studies, in turn, provide insights into the characteristics of the Doppler shift and its impact on communication performance. However, these studies do not establish performance-based criteria for determining when Doppler compensation can be omitted or how frequently the Doppler estimate used for compensation should be updated to keep the residual Doppler shift within the tolerable range. This paper investigates when Doppler 
compensation is necessary, how frequently the Doppler estimate 
should be updated, and how constellation design can enable 
continuous Doppler-safe operation, i.e., maintaining a 
communication link that satisfies a prescribed SINR 
requirement at all times without Doppler compensation 
through appropriate inter-satellite handovers.
\vspace{-3mm}
\subsection{Contributions}
This paper develops an analytical framework for characterizing Doppler compensation requirements and their implications for system and constellation design, aiming to answer the following questions:
\begin{enumerate}
    \item How much uncompensated Doppler can an OFDM LEO satellite communication system tolerate?

    \item During which portion of a satellite pass can Doppler compensation be safely omitted, and what fraction of the pass does this portion represent?

    \item When Doppler compensation is required, how frequently should the Doppler estimate be updated to maintain the specified performance requirement?

    \item What satellite density is required to maintain continuous Doppler-safe operation through inter-satellite handovers?

    \item How do system, orbital, and pass-geometry parameters affect Doppler compensation requirements and required satellite density?
\end{enumerate}

To answer these questions, we make the following contributions:

\begin{itemize}
    \item We derive a tractable lower bound on the per-subcarrier signal-to-interference-plus-noise ratio (SINR) of an OFDM LEO satellite link in the presence of Doppler-induced ICI. Based on this bound, we obtain a closed-form approximation of the maximum uncompensated Doppler shift that guarantees a target SINR requirement. 

    \item Building on a geometry-based Doppler model, we establish  that the Doppler magnitude decreases monotonically with  the satellite elevation angle over the visibility interval.  By combining this property with the derived OFDM Doppler  threshold, we identify the portion of a satellite pass  over which the target SINR requirement can be satisfied  without Doppler compensation.

    \item We derive the probability of operating in the Doppler-safe region by accounting for the non-uniform time distribution of the elevation angle during a satellite pass. 

    \item By interpreting the tolerable Doppler threshold as a residual Doppler constraint after compensation, we derive a closed-form sufficient interval for updating the Doppler estimate.

    \item We extend the Doppler-safe region analysis to constellation design and derive a lower bound on the required number of satellites per orbital plane.

    \item We investigate the impact of various system, orbital, and pass-geometry parameters on Doppler compensation requirements, estimation update intervals, and required satellite density.
\end{itemize}
\vspace{-3mm}
\subsection{Organization and Mathematical Notations}
Section~\ref{sec:sysmod} presents the OFDM LEO satellite communication system model and formulates the per-subcarrier SINR in the presence of Doppler-induced ICI. Section~\ref{sec:tolerable_Doppler} derives the tolerable uncompensated Doppler threshold corresponding to a target SINR requirement. Section~\ref{sec:Dopppler_analysis} relates this threshold to the satellite pass geometry, characterizes the Doppler-safe elevation angle region, and derives the probability of operating within this region. We derive a  sufficient Doppler estimation update interval in Section~\ref{sec:update_interval} and investigate how the relevant system, orbital, and pass geometry parameters affect this interval. Section~\ref{sec:constellation_design} explores the implications for constellation design and 
derives a lower bound on the number of satellites per 
orbital plane required for continuous Doppler-safe operation. Finally, Section~\ref{sec:conclusion} concludes the paper.

The key mathematical notations used 
throughout the paper are summarized in Table~\ref{tab:notations}. 
All notations are also defined upon their first occurrence 
in the text.
\begin{table}[t]
\centering
\caption{Summary of key mathematical notations.}
\label{tab:notations}
\footnotesize
\setlength{\tabcolsep}{4pt}
\renewcommand{\arraystretch}{1.15}
\begin{tabular}{c|l}
\hline
\textbf{Notation} & \textbf{Description} \\
\hline
$N$, $B$ & Number of subcarriers, bandwidth \\
$f_c$, $\Delta f$ & Carrier frequency, subcarrier spacing \\
$T_s$ & OFDM symbol duration \\
$L$ & Number of propagation paths \\
$\alpha_l$ & Complex gain of path $l$ \\
$\tau_l$, $\nu_l$ & Delay of path $l$, Doppler shift of path $l$ \\
$\gamma_n$ & SINR on subcarrier $n$ \\
$\gamma_0$ & Doppler-free per-subcarrier SNR \\
$\xi$ & SINR threshold (linear scale) \\
$R_E$, $R_S$ & Earth radius, orbital radius \\
$R$, $h$ & Slant range, satellite altitude \\
$\psi$, $\omega$ & Orbital inclination, relative angular velocity \\
$\phi$ & Geocentric separation angle \\
$\theta$ & Satellite elevation angle \\
$\theta_{\min}$, $\theta_{\max}$ & Min. elevation angle, max. elevation angle \\
$\nu_{\rm th}$ & Tolerable Doppler threshold \\
$\theta_\nu$ & Doppler-safe boundary elevation angle \\
$P_{\rm safe}$ & Doppler-safe probability \\
$T_{\rm upd}$ & Doppler estimation update interval \\
$P$ & Number of orbital planes \\
$N_{\rm sat}$ & Number of satellites per orbital plane \\
$N_{\rm sat}^{\min}$ & Min. number of satellites per orbital plane \\
\hline
\end{tabular}
\end{table}
\vspace{-4mm}
\section{System Model}
\label{sec:sysmod}
Consider an OFDM LEO satellite communication system in which a LEO satellite serves a ground user over $N$ subcarriers. The satellite and the user are each equipped with a single antenna.\footnote{The Doppler-related analyses in this paper are also applicable 
to multi-antenna satellite systems, since the array aperture is typically negligible 
relative to the satellite--user distance and all satellite 
antennas therefore experience essentially the same propagation 
geometry and Doppler shift.} We consider the complex-baseband representation of one OFDM symbol over the symbol interval $0\leq t<T_s$, without additional pulse-shaping filtering. The transmitted signal is
\begin{equation}
\label{eq}
x(t) = \sum_{n=0}^{N-1} x_n e^{j 2 \pi \frac{n}{T_s} t},
\qquad 0\leq t<T_s,
\end{equation}
where $x_n$ is the complex-valued symbol transmitted on subcarrier $n$, $T_s=1/\Delta f$ is the OFDM symbol duration, and $\Delta f=B/N$ is the subcarrier spacing, with $B$ denoting the bandwidth.
\vspace{-4mm}
\subsection{Channel Model}
The time-varying channel frequency response between the satellite and the user at time instant $t$ and frequency $f$ can be represented as \cite{you2020massive}
\begin{equation}
 h(t,f) =  \sum_{l = 0}^{L-1} \alpha_l e^{j2\pi(t\nu_l - f \tau_l)},  
\end{equation}
where $L$ is the number of propagation paths, $\alpha_l$ is the complex gain containing path-loss, antenna gains at both communication ends, and other attenuation factors, $\nu_l$ is the Doppler shift associated with path $l$, and $\tau_l$ is the corresponding propagation delay. Taking the inverse Fourier transform with respect to $f$, the channel in the time-delay domain can be expressed as
\begin{equation}
\label{eq:time_domain_channel}
  h(t,\tau) = \int_{-\infty}^{\infty} h(t,f) e^{j2\pi f\tau}d f =  
  \sum_{l=1}^L \alpha_l e^{j2\pi t \nu_l} \delta(\tau - \tau_l).  
\end{equation}
Using the standard input--output relation for a linear time-varying channel, the received signal at the user, excluding additive noise, is given by
\begin{equation}
\label{eq:received_signal_conv}
  y(t) =  \int_{-\infty} ^{\infty} h(t,\tau) x(t-\tau) d\tau = \sum_{l=1}^L \alpha_l e^{j2\pi t \nu_l} x(t - \tau_l).
\end{equation}

The OFDM demodulation for subcarrier $n$ is obtained by projecting the received signal onto the subcarrier's basis function over one OFDM symbol interval: 
\begin{align}
\tilde{y}_n
&= \frac{1}{T_s}\int_{0}^{T_s} y(t)e^{-j2\pi f_n t}\,dt \nonumber\\
&= \frac{1}{T_s}\int_{0}^{T_s}
\sum_{l=1}^{L}\alpha_l e^{j2\pi t\nu_l}
\sum_{m=0}^{N-1}x_m e^{j2\pi f_m(t-\tau_l)}
e^{-j2\pi f_n t}\,dt \nonumber\\
&= \sum_{m=0}^{N-1}x_m
\sum_{l=1}^{L}\alpha_l e^{-j2\pi f_m\tau_l}
\frac{1}{T_s}\int_{0}^{T_s}
e^{j2\pi(\nu_l+f_m-f_n)t}\,dt, 
\label{eq:demodulation}
\end{align}
with $f_n = \frac{n}{T_s}$.  The received signal on subcarrier $n$ consists of the signal transmitted on this subcarrier plus the signals transmitted on other subcarriers and leaked into subcarrier $n$ due to ICI. Specifically, we have
\begin{equation}
\label{eq:received_signal_sub_n}
 y_n = \tilde{y}_n + w_n = h_{n,n}x_n + \sum_{m \neq n} h_{n,m}x_m + w_n,   
\end{equation}
where $w_n \sim \mathcal{CN}(0,\sigma_n^2)$ is the additive white Gaussian noise on subcarrier $n$. 
Comparing \eqref{eq:demodulation} and \eqref{eq:received_signal_sub_n}, the channel coupling coefficient from transmitted subcarrier $m$ to received subcarrier $n$ can be obtained as 
\begin{equation}
\label{eq:channel_model}
  h_{n,m} = \sum_{l=1}^L \alpha_l e^{-j2\pi f_m \tau_l} \frac{1}{T_s} \int_{0}^{T_s} e^{j2\pi(v_l + f_m - f_n)t} dt.   
\end{equation}
 By evaluating the integral in (8) using the identity
$\frac{1}{T_s}\int_0^{T_s} e^{j2\pi at}\,dt
= e^{j\pi aT_s}\mathrm{sinc}(aT_s)$,
with $a=\nu_l+f_m-f_n$, and using $f_m-f_n=(m-n)/T_s$,
the coupling coefficients can be expressed as 
\begin{equation}
\label{eq:coupling_coeffs}
  h_{n,m} = \sum_{l=1}^L \alpha_l e^{-j2\pi \frac{m}{T_s} \tau_l} e^{j\pi(\nu_l T_s + (m-n))} \mathrm{sinc}(\nu_l T_s + (m-n)).  
\end{equation}
When the Doppler shift is zero, i.e., $\nu_l = 0,\,\forall l$, there is no leakage between subcarriers because $\mathrm{sinc}(m - n) = 0$ for the non-zero integer $m-n$. A non-zero Doppler shift, however, breaks the orthogonality between OFDM subcarriers.
\vspace{-4mm}
\subsection{Signal-to-Interference-Plus-Noise Ratio}
Assuming that the transmit power of $x_n$ is $p_n$, the SINR on this subcarrier is 
\begin{equation}
\label{eq:sinr}
   \gamma_n  = \frac{p_n |h_{n,n}|^2}{\sum_{m \neq n} p_m|h_{n,m}|^2 + \sigma_n^2}.
\end{equation}
 Leaking part of the signal transmitted on subcarrier $m$  into subcarrier $n$ causes interference among the subcarriers and degrades the SINR. 
When Doppler compensation is not applied, the impairment is determined by the absolute Doppler shift, as considered in Sections~\ref{sec:tolerable_Doppler} and \ref{sec:Dopppler_analysis}. When Doppler compensation is employed, the relevant impairment is instead determined by the residual Doppler shift after compensation. This case is considered in Section~\ref{sec:update_interval}.

Since the satellite altitude is much larger than the local
scattering region around the user, the propagation paths
experience nearly identical satellite-induced Doppler
shifts \cite{you2020massive}. Furthermore, motivated by
the small delay spread in satellite communication
channels \cite{Tuninato2024fiveG}, we neglect multipath-induced
frequency selectivity to isolate the impact of Doppler
on OFDM system performance. Accordingly, we assume
$\nu_l = \nu$ and $\tau_l = \tau,\, \forall l$
in the remainder of the paper. Under this assumption, the coupling coefficient in \eqref{eq:coupling_coeffs} becomes
\begin{equation}
h_{n,m}
=
\left(\sum_{l=1}^{L}\alpha_l\right)
e^{-j2\pi \frac{m}{T_s}\tau}
e^{j\pi(\nu T_s+m-n)}
\mathrm{sinc}\!\left(\nu T_s+m-n\right).
\end{equation}
\vspace{-4mm}
\section{Tolerable Doppler Shift Range}
\label{sec:tolerable_Doppler}
Our objective is to determine the range of Doppler shift values that can be considered acceptable. To this end, we require the SINR on each subcarrier to remain above a prescribed threshold, i.e.,
\begin{equation}
   \gamma_n \geq \gamma_{\mathrm{th}},~~\forall n. 
\end{equation}

To obtain a tractable expression for the per-subcarrier SINR, we adopt a common baseline assumption in OFDM systems, where the transmit power is equally allocated among the subcarriers and the noise variance is identical across subcarriers. Under this assumption, the following lemma
provides a tractable lower bound on the per-subcarrier SINR.

\begin{lemma}
\label{lem1}
Assume equal transmit power allocation and identical noise variance across subcarriers, i.e., $p_n = p$ and $\sigma_n^2 = \sigma^2,\,\forall n$. The per-subcarrier SINR is lower bounded as
\begin{equation}
\label{eq:SINR_simplified}
\gamma_n \geq
\frac{p\beta \mathrm{sinc}^2(\nu T_s)}
{p\beta\left(1-\mathrm{sinc}^2(\nu T_s)\right)+\sigma^2},
\quad \forall n,
\end{equation}
where $\beta = |\sum_{l=1}^L \alpha_l|^2$. The bound becomes increasingly tight when the total number of subcarriers, $N$, is large and the considered subcarrier is sufficiently far from both band edges.
\end{lemma}

\begin{IEEEproof}
Please refer to Appendix~\ref{app:proof_lemma1}.
\end{IEEEproof}

We specify the SINR requirement by imposing an absolute
target on each subcarrier. Using the SINR lower bound
presented in Lemma~\ref{lem1}, the SINR requirement is
guaranteed if
\begin{equation}
\label{eq: sinc2_threshold}
\mathrm{sinc}^2(\nu T_s)
\geq
\frac{\xi(\gamma_0+1)}
{\gamma_0(1+\xi)},
\end{equation}
where $\xi$ is the target SINR threshold in linear scale and $\gamma_0 = p \beta/\sigma^2$ is the Doppler-free per-subcarrier signal-to-noise ratio (SNR). 
The condition in \eqref{eq: sinc2_threshold} is feasible only when \(\xi \leq \gamma_0\).  When \(\xi>\gamma_0\), the right-hand side of \eqref{eq: sinc2_threshold} becomes greater than $1$, whereas \(\mathrm{sinc}^2(\nu T_s)\leq 1\) for any \(\nu\). Therefore, if \(\xi>\gamma_0\), the SINR target cannot be satisfied for any Doppler shift.
This is intuitive because the SINR target cannot exceed the Doppler-free per-subcarrier SNR, which represents the maximum attainable SINR in the absence of Doppler-induced ICI. 
Moreover,  when \(\xi=\gamma_0\), the right-hand side of \eqref{eq: sinc2_threshold} becomes $1$, and the condition can be satisfied only when \(\nu=0\). Hence, a nonzero tolerable Doppler range exists only when \(\xi<\gamma_0\).

\begin{figure}
    \centering
    \includegraphics[width=0.97\linewidth]{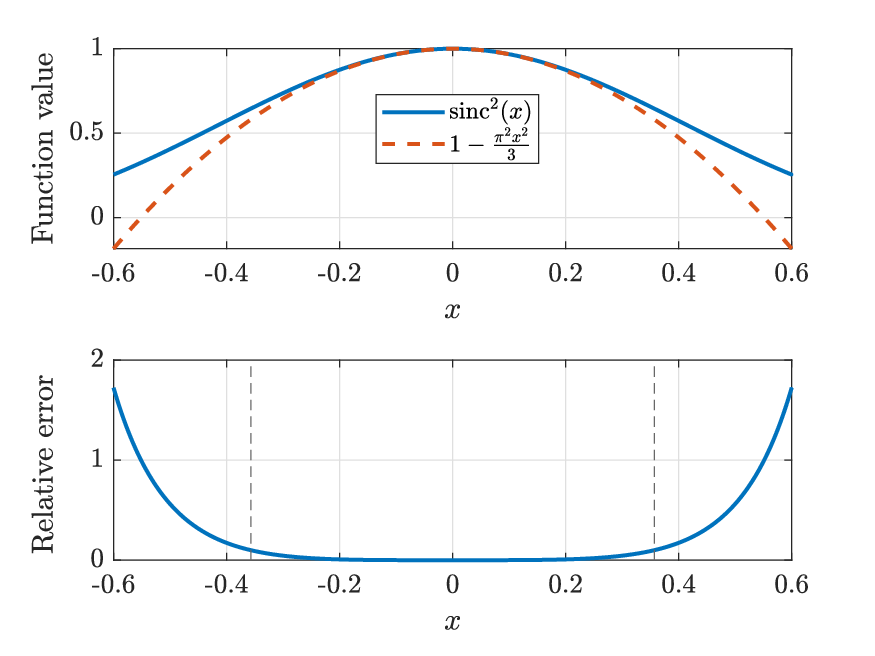}
    \caption{Comparing $\mathrm{sinc}^2(x)$ and its approximation $1 - \frac{\pi^2 x^2}{3}$. }
\label{fig:sinc2_approx}
\vspace{-4mm}
\end{figure}

To derive a tractable closed-form expression for the tolerable Doppler shift range, we use the second-order Taylor approximation of $\mathrm{sinc}^2(x)$ around $x=0$, given by
\begin{equation}
\label{eq:sinc2_approx}
    \mathrm{sinc}^2(x) \approx 1-\frac{\pi^2x^2}{3}.
\end{equation}
This approximation follows from the Taylor expansion
$\sin(\pi x)=\pi x-\frac{(\pi x)^3}{6}+\mathcal{O}(x^5)$, which gives
$\mathrm{sinc}^2(x)=1-\frac{\pi^2x^2}{3}+\mathcal{O}(x^4)$.

Fig.~\ref{fig:sinc2_approx} compares
$\mathrm{sinc}^2(x)$ with its approximation in
\eqref{eq:sinc2_approx} and illustrates the corresponding
relative error. The upper panel shows that
$\mathrm{sinc}^2(x)$ is well approximated by
$1-\frac{\pi^2x^2}{3}$ for small values of $|x|$. The lower
panel shows the relative error between the two functions,
where the vertical dashed lines indicate the points at which
the relative error reaches $0.1$. In particular, the relative
error remains below $0.1$ for approximately
$|x|\leq 0.3572$.
Thus, adopting $0.1$ as the maximum acceptable relative error for the approximation in \eqref{eq:sinc2_approx}, we arrive at
\begin{equation}
|\nu|T_s \leq 0.3572
\quad \Longleftrightarrow \quad
|\nu| \leq 0.3572\Delta f,
\label{eq:approx_accuracy_region}
\end{equation}
which shows that the approximation remains sufficiently accurate when the Doppler shift magnitude is no more than approximately $35.7\%$ of the subcarrier spacing. We next determine the SINR requirements for which the tolerable Doppler range lies within this accuracy region. In the high-SNR regime, the exact SINR condition in \eqref{eq: sinc2_threshold} becomes
\begin{equation}
\mathrm{sinc}^2(\nu T_s) \geq \frac{\xi}{1+\xi}.
\end{equation}
Since $\mathrm{sinc}^2(x)$ is decreasing over the considered range, requiring the boundary of the tolerable Doppler range to satisfy $|\nu|T_s\leq0.3572$ is equivalent to
\begin{equation}
\frac{\xi}{1+\xi}
\geq
\mathrm{sinc}^2(0.3572),
\end{equation}
yielding 
$\xi
\geq
 1.815$, 
or equivalently 
$\xi \geq 2.59\,$dB.
Hence, for SINR thresholds above $2.59$ dB, the entire tolerable Doppler range in the high-SNR regime lies within the region where the relative error of the approximation in \eqref{eq:sinc2_approx} is below $0.1$. Since the finite-SNR tolerable Doppler range is no larger than its high-SNR counterpart, this condition is also sufficient for the finite-SNR case.

Using the approximation in \eqref{eq:sinc2_approx} and setting $x=\nu T_s$, the condition in \eqref{eq: sinc2_threshold} can be written as
\begin{equation}
1-\frac{\pi^2 \nu^2 T_s^2}{3} \ge \frac{\xi (\gamma_0 + 1)}{ \gamma_0 (1+\xi)}.
\end{equation}
After some rearrangements, we obtain 
\begin{equation}
\label{eq:doppler_range}
 |\nu|\le
\frac{1}{T_s}\sqrt{\frac{3}{\pi^2 (1+ \xi)}\left(1-\frac{\xi}{\gamma_0}\right)}.
\end{equation}
The inequality in \eqref{eq:doppler_range} can be interpreted as an upper bound on the magnitude of the uncompensated Doppler shift that can be tolerated for a given Doppler-free SNR $\gamma_0$ and SINR requirement $\xi$. Accordingly, we define the corresponding tolerable Doppler threshold as 
\begin{equation}
\label{eq:Doppler_threshold}
\nu_{\rm th}
=    \frac{1}{T_s}\sqrt{\frac{3}{\pi^2 (1+ \xi)}\left(1-\frac{\xi}{\gamma_0}\right)} .
\end{equation}
The Doppler threshold in \eqref{eq:Doppler_threshold} is an increasing function of the Doppler-free per-subcarrier SNR $\gamma_0$. Therefore, a larger Doppler-free SNR allows for a larger tolerable Doppler shift. In the high-SNR regime, i.e., as \(\gamma_0\rightarrow\infty\), the
threshold in \eqref{eq:Doppler_threshold} converges to
\begin{equation}
\label{eq:doppler-thr-inf}
\nu_{\rm th}
=
\frac{1}{T_s}
\sqrt{
\frac{3}{\pi^2(1+\xi)}
}.
\end{equation}
Equation~\eqref{eq:doppler-thr-inf} shows that, once the Doppler-free SNR $\gamma_0$ is sufficiently larger than the prescribed SINR threshold $\xi$, the tolerable Doppler shift becomes approximately independent of $\gamma_0$ and is determined only by $\xi$ and the OFDM symbol duration, or equivalently the subcarrier spacing.
Such operating conditions can arise in satellite links with sufficient link margin, for example at favorable elevation angles and with high antenna gains.
\vspace{-3mm}
\section{Geometry-Based Doppler Characterization}
\label{sec:Dopppler_analysis}
\begin{figure}[t!]
  \centering
   \begin{overpic}[scale = 0.35]{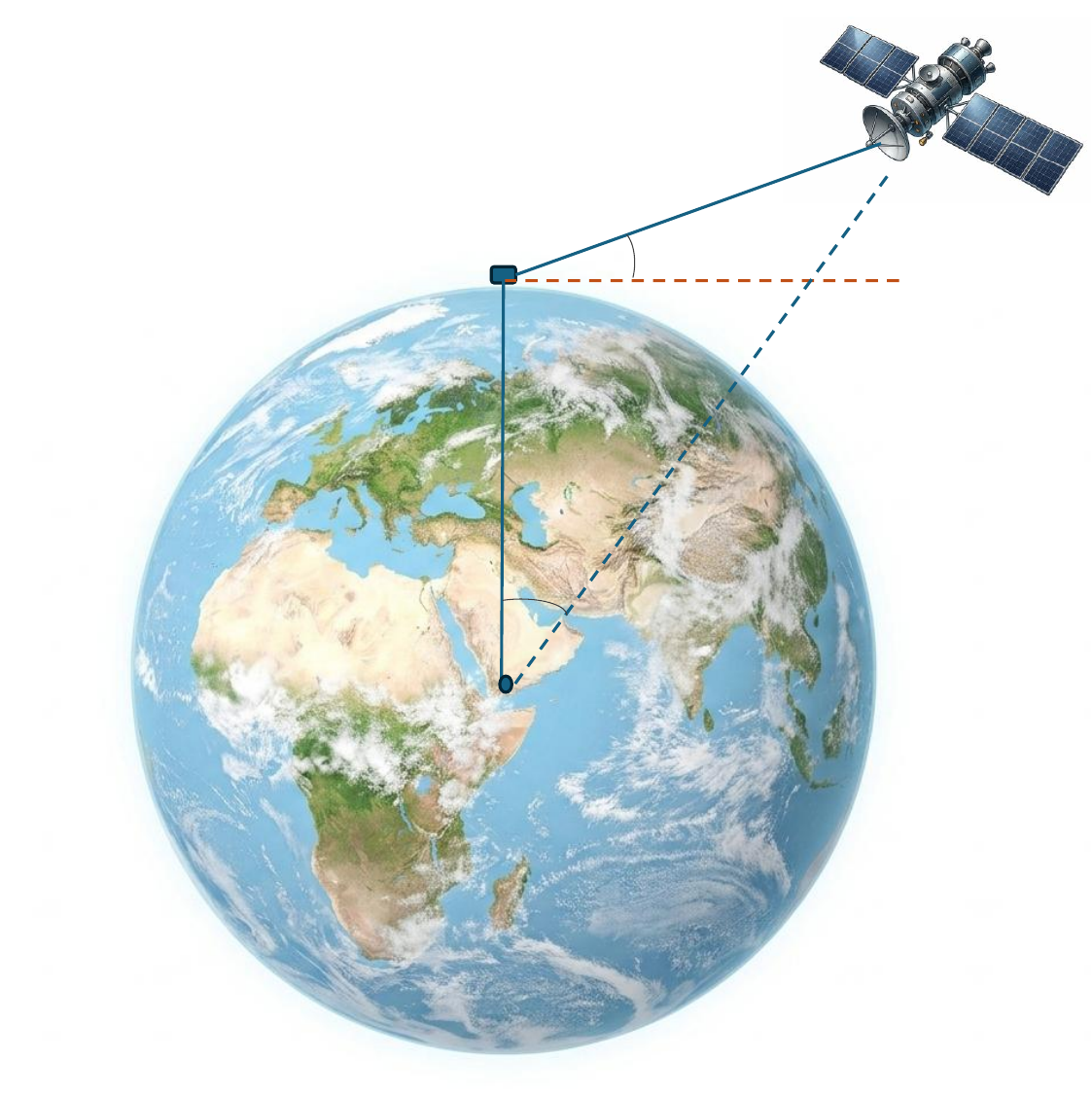}
  \put(48.5,47){\small $\varphi$}
  \put(60,75.8){\small $\theta$}
  \put(62,83){\small $R$}
  \put(38,48){\small $R_E$}
  \put(72,68.5){\small $R_S$}
  \put(40.7,78){\small User}
  \put(86.6,77.7){\small Satellite}
   \end{overpic}
\caption{Geometry of the considered LEO satellite communication system.}
\label{fig:system}
\end{figure}
Fig.~\ref{fig:system} illustrates the system geometry of the considered LEO satellite communication scenario. Let $R_E$ denote the Earth radius and $R_S$ the distance from the satellite to the Earth center, i.e., $R_S=R_E+h$ for a circular orbit of altitude $h$. The slant range between the satellite and the ground user can be written as
\begin{equation}
\label{eq:slant_range}
R=\sqrt{R_E^2+R_S^2-2R_E R_S\cos\!\big(\varphi\big)},
\end{equation}
where $\varphi$ is the geocentric separation angle between the user and the satellite. Specifically, it is the angle measured at the Earth
center between the lines connecting the Earth center to the ground user and to the satellite.
Following \cite{Ali1998Doppler}, $\varphi$ is parametrized as 
\begin{equation}
\label{eq:cos_varphi_model}
\cos\!\big(\varphi\big)=\cos(\varphi_{\min})\cos\!\big(u(t)\big), 
~~
u(t)\triangleq \omega (t-t_0),
\end{equation}
where $t_0$ is the time of maximum elevation, i.e., the closest approach, and $\varphi_{\min}$ denotes the corresponding geocentric angle between the user and the satellite, which is the minimum geocentric separation during the pass. Furthermore, $\omega$ is the relative angular velocity of 
the satellite with respect to the ground user, given by 
\begin{equation}
\omega = \sqrt{\left(\frac{GM}{R_S^3}\right)}-\omega_E \cos(\psi),
\label{eq:omega_model}
\end{equation}
where $G$ is Newton's gravitational constant, $M$ is the mass of Earth, $\omega_E$ is the angular velocity of Earth's rotation, and $\psi$ is the orbit inclination.

The Doppler shift is expressed as
\begin{equation}
\label{eq:doppler_shift}
\nu=- \frac{f_c}{c}v_r=- \frac{f_c}{c}\frac{d R}{dt},
\end{equation}
where $v_r$ is the radial velocity, $f_c$ is the carrier frequency, and $c$ is the speed of light. Substituting \eqref{eq:slant_range} into \eqref{eq:doppler_shift} and using 
\begin{equation}
\cos\!\big(u(t)\big)=\frac{\cos\!\big(\varphi\big)}{\cos(\varphi_{\min})},
~~
\sin\!\big(u(t)\big)=\pm \sqrt{1-\Big(\tfrac{\cos(\varphi)}{\cos(\varphi_{\min})}\Big)^2},
\end{equation}
the Doppler shift can be characterized as 
\begin{equation}
\label{eq:doppler_varphi}
\nu=
\pm \frac{f_c}{c}\,
\frac{R_E R_S\,\omega \sqrt{\cos^2(\varphi_{\min})-\cos^2(\varphi)}}{\sqrt{R_E^2+R_S^2-2R_E R_S\cos\!\big(\varphi\big)}},
\end{equation}
where the sign ``$+$'' corresponds to the approaching pass and ``$-$'' refers to the receding pass.
\vspace{-3mm}
\subsection{Visibility Interval} 
The visibility interval refers to the angular interval over which a line of sight (LoS) link between the satellite and the ground user is geometrically available. Denoting the elevation angle by $\theta$ and considering the triangle formed by the Earth center, the user, and the satellite as in Fig.~\ref{fig:system}, we obtain
\begin{align}
 &\frac{R_S}{\sin(\frac{\pi}{2}+\theta)} = \frac{R_E}{\sin(\frac{\pi}{2} - \theta - \varphi)} \Rightarrow \nonumber \\ 
 & R_S \cos(\theta + \varphi) = R_E \cos(\theta), 
\end{align}
which results in
\begin{align}
\label{eq:varphi-theta_relationship}
 \varphi (\theta) = \cos^{-1} \left( \frac{R_E}{R_S} \cos(\theta)\right) - \theta.     
\end{align}
Communication is possible when $\theta \in [\theta_{\min}, \theta_{\max}] \subseteq [0,90^\circ]$, where $\theta_{\max}$ corresponds to the instant of closest approach.

\subsection{Doppler Shift Variation with Elevation Angle}
In this subsection, we investigate how the Doppler shift varies with the elevation angle. This will later help us identify the elevation angle region over which an uncompensated Doppler shift can be tolerated. 
We begin by presenting the following proposition.

\begin{proposition}
\label{prop:doppler_elevation_monotonicity}
 The Doppler shift magnitude is monotonically decreasing with respect to the nonnegative elevation angle \(\theta\in[\theta_{\min},\theta_{\max}]\subseteq[0,90^\circ]\).
\end{proposition}

\begin{IEEEproof}
Please refer to Appendix~\ref{app:proof_proposition1}.
\end{IEEEproof}
\begin{figure}
    \centering
    \includegraphics[width=0.97\linewidth]{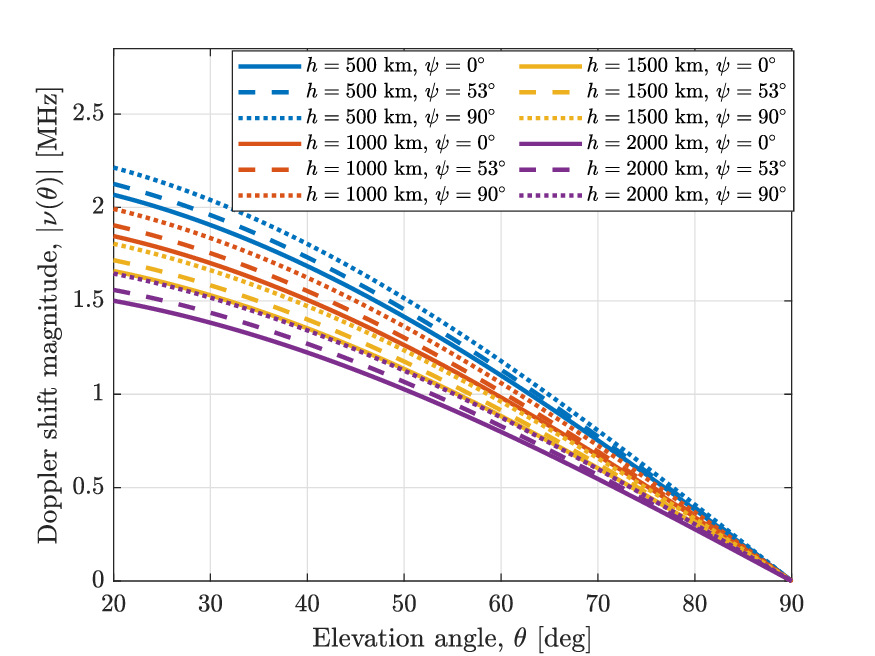}
    \caption{Doppler shift magnitude versus elevation angle for different orbital altitudes and inclination angles.  }
\label{fig:doppler_elev}
\vspace{-4mm}
\end{figure} 

Fig.~\ref{fig:doppler_elev} shows the Doppler shift magnitude as a function of the elevation angle, where the visibility range is assumed to be \([20^\circ,90^\circ]\).
The carrier frequency is set to \(f_c=100\)\,GHz, and the standard Earth parameters \(G=6.67\times 10^{-11}\)\,$\text{m}^{3}\text{kg}^{-1}\text{s}^{-2}$, \(M=5.97\times 10^{24}\)\,\text{kg}, and \(\omega_E=7.29\times 10^{-5}\)\,$\text{rad}/\text{s}$ are used.
Different orbital altitudes and inclination angles are considered. We can see that the Doppler shift magnitude decreases as the elevation angle increases, which is consistent with Proposition~\ref{prop:doppler_elevation_monotonicity}. 
This is because, as the satellite approaches the maximum elevation point, the radial component of its relative velocity with respect to the ground user decreases. At the instant of closest approach, the LoS direction is perpendicular to the satellite motion, and hence the radial velocity, and consequently the Doppler shift, becomes zero.
It can also be observed that lower orbital altitudes result in larger Doppler shifts. The main reason is that lower-altitude satellites have larger orbital angular velocities, which leads to a larger Doppler shift magnitude. For the special case of a zenith pass, i.e.,
\(\theta_{\max}=90^\circ\), this behavior can be verified analytically.
In this case, \(\varphi_{\min}=0\), and according to \eqref{eq:doppler_varphi}, the Doppler magnitude reduces
to
\begin{equation}
|\nu|
=
\frac{f_c}{c}
\frac{
R_E R_S \omega \sin(\varphi)
}{
R
}.
\end{equation}
Considering the
triangle formed by the Earth center, the user, and the satellite in Fig.~\ref{fig:system}, the law of sines gives
\begin{equation}
\frac{R}{\sin(\varphi)}
=
\frac{R_S}{\cos(\theta)},
\end{equation}
resulting in the Doppler shift magnitude 
\begin{equation}
\label{eq:doppler_zenith}
|\nu|
=
\frac{f_c}{c}R_E\, \omega \cos(\theta).
\end{equation}
With the angular velocity given in \eqref{eq:omega_model}, we obtain
\begin{equation}
\frac{\partial \omega}{\partial R_S}
=
-\frac{3}{2}\sqrt{GM}R_S^{-5/2}<0.
\end{equation}
Thus, for any fixed \(0\leq\theta<90^\circ\),
\begin{equation}
\frac{\partial |\nu|}{\partial R_S}
=
\frac{f_c}{c}R_E\cos(\theta)
\frac{\partial \omega}{\partial R_S}
<0.
\end{equation}
The same trend, namely the decrease of the Doppler magnitude with \(R_S\), is also observed numerically for non-zenith passes \((\theta_{\max}<90^\circ)\). However, obtaining a compact analytical proof in such cases is less straightforward, since \(R_S\) affects several coupled terms, including \(R\), \(\omega\), and \(\varphi\). 
Intuitively, among these \(R_S\)-dependent terms, the angular velocity is strongly affected by the orbital radius through the \(R_S^{-3/2}\) dependence in $\sqrt{\frac{GM}{R_S^3}}$. Thus, as \(R_S\) increases, the  angular velocity decreases, consequently reducing the Doppler magnitude.
 
Furthermore, the Doppler shift magnitude increases with the inclination angle. Specifically, the inclination angle affects the Doppler magnitude through the angular velocity in \eqref{eq:omega_model}. In a broader sense,  orbital inclination also affects satellite
visibility at a given user location \cite{Okati2022Nonhomogeneous},
but we focus on a fixed-pass geometry here. 
For \(\psi\in[0^\circ,90^\circ]\), we have
\begin{equation}
\frac{\partial \omega}{\partial \psi}
=
\omega_E\sin(\psi)
\geq 0.
\end{equation}
Hence, the angular velocity increases with \(\psi\), and since
the Doppler shift magnitude is proportional to \(\omega\), larger
inclination angles result in larger Doppler shifts. This trend is observed in Fig.~\ref{fig:doppler_elev}, where the polar-orbit case
\((\psi=90^\circ)\) produces the largest Doppler magnitude for each orbital altitude, while the equatorial-orbit case \((\psi=0^\circ)\) produces the smallest.

\subsection{Elevation Angle Range for Tolerable Uncompensated Doppler}

\begin{figure}[t!]
  \centering
   \begin{overpic}[scale = 0.35]{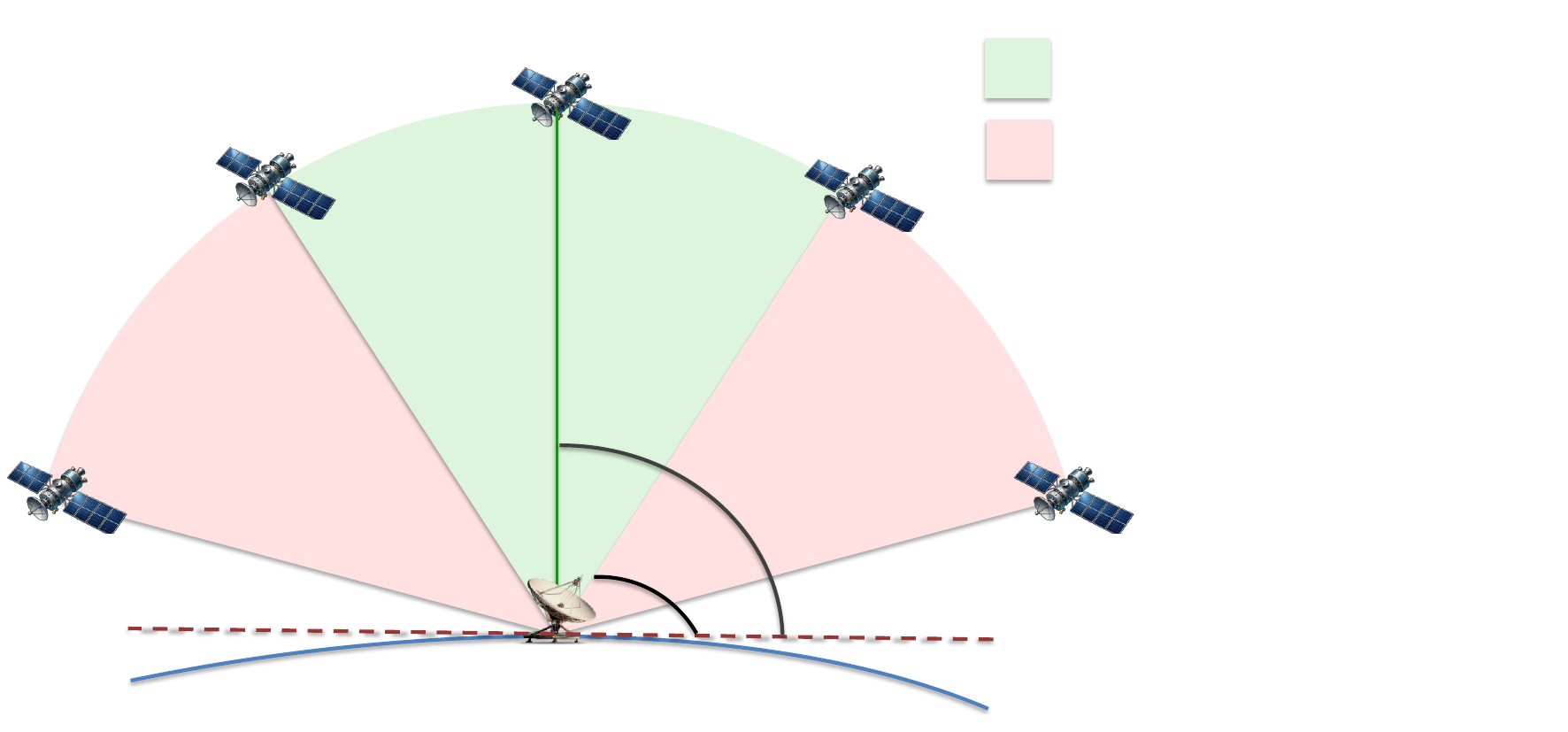}
  \put(68.7,41){\small Doppler-safe}
  \put(68.7,35.9){\small Doppler-limited}
  \put(41,11){\small $\theta_\nu$}
  \put(47.9,14.9){\small $\theta_{\max}$}
  \put(66,5.5){\small $\theta = 0^\circ$}
   \end{overpic}
\caption{Illustration of the Doppler-safe and Doppler-limited regions over a satellite pass.}
\label{fig:dop_safe}
\vspace{-4mm}
\end{figure}

Let $\nu_{\rm th}$ denote the tolerable Doppler threshold derived in Section~\ref{sec:tolerable_Doppler}, given by \eqref{eq:Doppler_threshold} in the general finite-SNR case and by \eqref{eq:doppler-thr-inf} in the high-SNR regime. From Proposition~\ref{prop:doppler_elevation_monotonicity}, $|\nu|$ is monotonically decreasing with respect to $\theta$ over the visibility interval $[\theta_{\min},\theta_{\max}]$. In addition, at the instant of maximum elevation $\theta_{\max}$, the satellite is at the closest approach, and the radial velocity is zero; hence,
\begin{equation}
|\nu(\theta_{\max})|=0.
\end{equation}
Therefore, provided that $|\nu(\theta_{\min})|>\nu_{\mathrm{th}}$, there exists a unique angle $\theta_{\nu}\in[\theta_{\min},\theta_{\max}]$ such that
\begin{equation}
|\nu(\theta_{\nu})|=\nu_{\mathrm{th}}.
\end{equation}
Hence, the tolerable elevation angle interval can be given by $\theta \in [\theta_{\nu},\theta_{\max}]$ for which $|\nu(\theta)| \le \nu_{\mathrm{th}}$. Since $|\nu(\theta)|$ is monotonic over $[\theta_{\min},\theta_{\max}]$, the value of $\theta_{\nu}$ can be readily obtained by a bisection search over this interval. If $|\nu(\theta_{\min})|\le \nu_{\mathrm{th}}$, then the entire visibility interval is tolerable and we simply have $\theta_{\nu}=\theta_{\min}$.
Fig.~\ref{fig:dop_safe}
 provides a schematic illustration of the Doppler-safe and Doppler-limited portions of a satellite pass. The region $\theta\in[\theta_\nu,\theta_{\max}]$ is Doppler-safe, since the uncompensated Doppler magnitude remains below $\nu_{\rm th}$, whereas the lower-elevation portions of the pass are Doppler-limited.
For the special case of a zenith pass (\(\theta_{\max}=90^\circ\)),
the boundary angle can be obtained in closed-form. Using \eqref{eq:doppler_zenith}, \(|\nu(\theta_\nu)|=\nu_{\rm th}\) provides
\begin{equation}
\label{eq:theta_nu_zenith}
\theta_\nu
=
\cos^{-1}
\left(
\frac{c\nu_{\rm th}}{f_cR_E|\omega|}
\right).
\end{equation}

\begin{figure}[t]
    \centering
    \includegraphics[width=0.97\linewidth]{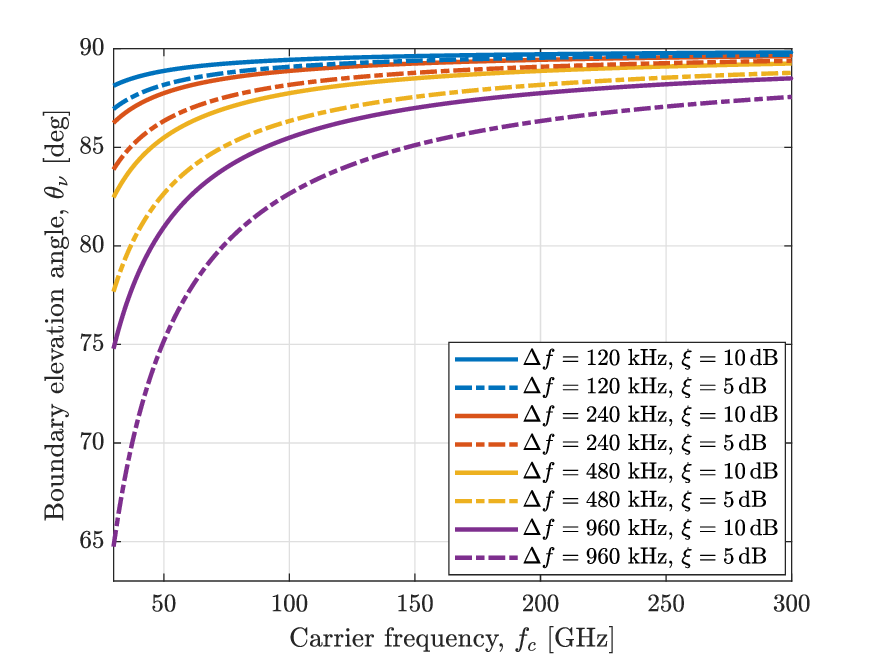}
    \caption{Boundary elevation angle versus carrier frequency for different subcarrier spacings and SINR thresholds.}
\label{fig:elev_boundary}
\vspace{-4mm}
\end{figure}

Fig.~\ref{fig:elev_boundary} illustrates the boundary elevation angle \(\theta_\nu\) as a function of the carrier frequency. The carrier frequency is varied from \(30\)\,GHz to \(300\)\,GHz, covering the mmWave and sub-THz frequency ranges. The simulation is performed for  \(\Delta f\in\{120,240,480,960\}\)\,kHz, and \(\xi \in\{5,10\}\)\,dB, considering the high-SNR Doppler threshold in \eqref{eq:doppler-thr-inf}. The altitude is $h = 1000$\,km, the orbit inclination is $\psi = 53^\circ$, and other simulation parameters are the same as those used in Fig.~\ref{fig:doppler_elev}.

As expected, the boundary elevation angle $\theta_\nu$ increases
with the carrier frequency, indicating that Doppler compensation
is required over a larger portion of the pass. Similarly, smaller
subcarrier spacings and more stringent SINR requirements reduce
the tolerable Doppler threshold, thereby increasing $\theta_\nu$.
Consequently, the most restrictive case corresponds to
$\Delta f=120$ kHz and $\xi=10$ dB, while the least restrictive
case corresponds to $\Delta f=960$ kHz and $\xi=5$ dB.

\vspace{-4mm}
\subsection{Probability of Operating in the Doppler-Safe Region}
\label{sec:Doppler-safe-prob}
For a given satellite pass, the elevation angle is not uniformly distributed over time, as it varies more slowly near the closest approach. Hence, the probability of operating within an elevation angle interval should be characterized by its corresponding time duration rather than its angular width \cite{Li2002analytical}. For a pass with maximum elevation angle $\theta_{\max}$, the time duration during which the satellite remains above a given elevation angle $\theta$ is given by 
\begin{equation}
\label{eq:T_theta}
  T(\theta) = \frac{2}{\omega} \cos^{-1} \left( \frac{\cos(\varphi(\theta))}{\cos(\varphi(\theta_{\max}))}\right), \quad \theta \in [\theta_{\min},\theta_{\max}],
\end{equation}
where $\varphi(\theta)$ is given in \eqref{eq:varphi-theta_relationship}.
Using the derived elevation angle interval
$[\theta_\nu,\theta_{\max}]$, we can obtain the probability of
operating in the guaranteed Doppler-safe region as
\begin{equation}
\label{eq:safe_Doppler_probability}
P_{\mathrm{safe}}
\triangleq \Pr\{\theta \geq \theta_\nu\}
= \frac{T(\theta_\nu)}{T(\theta_{\min})}=
\frac{
\cos^{-1}\left(
\frac{\cos(\varphi(\theta_\nu))}
{\cos(\varphi(\theta_{\max}))}
\right)}
{
\cos^{-1}\left(
\frac{\cos(\varphi(\theta_{\min}))}
{\cos(\varphi(\theta_{\max}))}
\right)
}.
\end{equation}
Since the SINR requirement is satisfied throughout 
$[\theta_\nu,\theta_{\max}]$, $P_{\mathrm{safe}}$ represents 
the probability of guaranteeing $\gamma_n\geq\gamma_{\mathrm{th}}$.
For $\theta_{\max}=90^\circ$, substituting 
\eqref{eq:varphi-theta_relationship} and \eqref{eq:theta_nu_zenith} 
into \eqref{eq:safe_Doppler_probability} yields
\begin{align}
&\mathrm{Pr}\{\theta \geq \theta_\nu \mid \theta_{\max}=90^\circ\}
= \frac{\varphi(\theta_\nu)}{\varphi(\theta_{\min})} \notag \\
&=
\frac{
\cos^{-1}\!\left(
\frac{c\nu_{\rm th}}
{f_cR_S|\omega|}
\right)
-
\cos^{-1}\!\left(
\frac{c\nu_{\rm th}}
{f_cR_E|\omega|}
\right)
}{
\cos^{-1}\!\left(
\frac{R_E}{R_S}\cos\theta_{\min}
\right)
-\theta_{\min}
}.
\end{align}
\begin{figure}[t]
    \centering
    \includegraphics[width=0.97\linewidth]{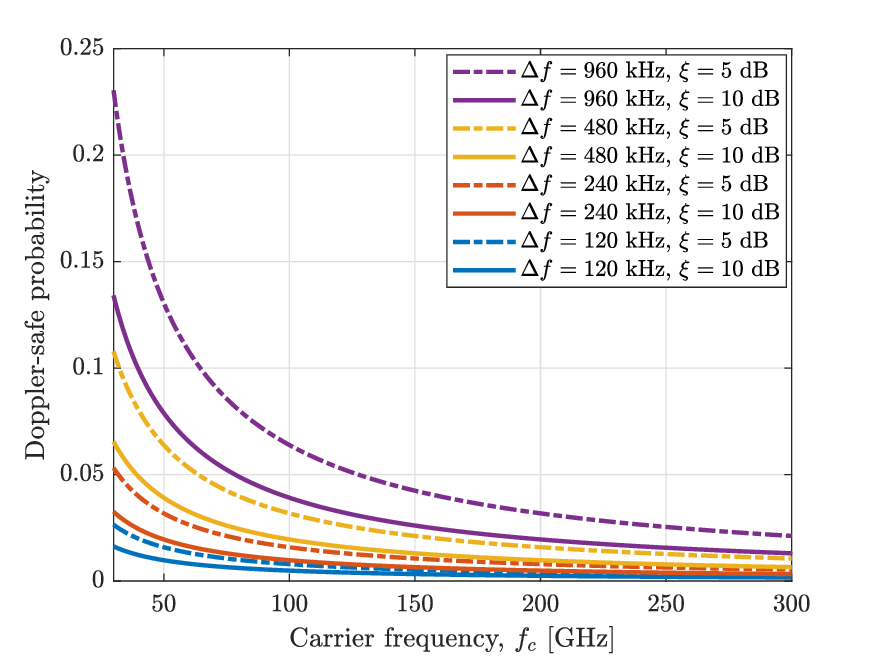}
    \caption{Doppler-safe probability versus carrier frequency for different subcarrier spacings and SINR thresholds.}
\label{fig:doppler_safe}
\vspace{-3mm}
\end{figure} 
\begin{figure}[t]
    \centering
    \includegraphics[width=0.97\linewidth]{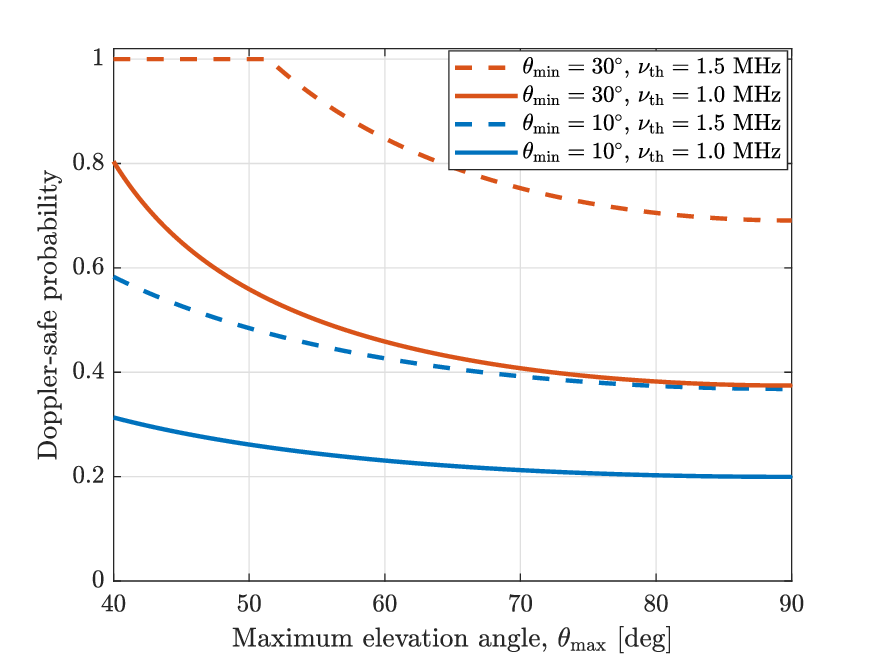}
    \caption{Doppler-safe probability versus maximum elevation angle  for different minimum elevation angles and Doppler thresholds.}
\label{fig:doppler_safe_elev}
\vspace{-5mm}
\end{figure} 

Fig.~\ref{fig:doppler_safe} illustrates the probability of operating in the Doppler-safe region as a function of the carrier frequency for the zenith-pass case. The same carrier frequency range, subcarrier spacings, and SINR thresholds as those in Fig.~\ref{fig:elev_boundary} are considered. 
It can be observed that the Doppler-safe probability decreases as the carrier frequency increases. This behavior follows directly from the fact that larger carrier frequencies produce larger Doppler shifts, which increase the boundary elevation angle \(\theta_\nu\). As \(\theta_\nu\) moves closer to \(\theta_{\max}\), the time duration over which \(|\nu(\theta)|\leq \nu_{\rm th}\) becomes shorter, and hence the Doppler-safe probability decreases.
The figure also shows that larger subcarrier spacings lead to higher Doppler-safe probabilities because increasing \(\Delta f\) allows a larger portion of the satellite pass to satisfy the uncompensated Doppler condition.
Furthermore, the Doppler-safe probability decreases when the SINR threshold increases from \(\xi=5\) dB to \(\xi=10\) dB. A larger SINR requirement allows less Doppler-induced ICI, which reduces \(\nu_{\rm th}\), increases \(\theta_\nu\), and consequently decreases the portion of the pass that remains Doppler-safe. 

Fig.~\ref{fig:doppler_safe_elev} shows the Doppler-safe probability as a function of the maximum elevation angle \(\theta_{\max}\). The carrier frequency is set to \(f_c=100\)\,GHz. Two minimum elevation angles,
\(\theta_{\min}=10^\circ\) and \(\theta_{\min}=30^\circ\), and two Doppler thresholds, \(\nu_{\rm th}=1\)\,MHz and \(\nu_{\rm th}=1.5\,\)MHz, are considered. All other simulation parameters are the same as those used in the previous figures.

The Doppler-safe probability decreases as the maximum elevation angle \(\theta_{\max}\) increases.  The reason for this trend is not immediately clear from \eqref{eq:safe_Doppler_probability}, since the probability depends nonlinearly on \(\theta_{\max}\), and the boundary elevation angle \(\theta_\nu\) is itself a function of \(\theta_{\max}\). As \(\theta_{\max}\) increases, the minimum geocentric separation angle \(\varphi_{\min}=\varphi(\theta_{\max})\) decreases.  This increases the Doppler magnitude at a given elevation angle since the Doppler magnitude in \eqref{eq:doppler_varphi} depends on \(\cos(\varphi_{\min})\). 
Therefore, for the same Doppler threshold \(\nu_{\rm th}\), the boundary elevation angle \(\theta_\nu\) shifts toward higher values.
At the same time, the Doppler-safe probability is determined by the ratio between the Doppler-safe time duration and the total visibility duration. Both of these durations depend on \(\theta_{\max}\). The total visibility duration increases with \(\theta_{\max}\). On the other hand, the Doppler-safe duration depends on how the boundary elevation angle \(\theta_\nu\) changes with \(\theta_{\max}\).
Hence, the observed trend in Fig.~\ref{fig:doppler_safe_elev} results from the combined effect of the upward shift of \(\theta_\nu\) and the increase in the total visibility duration. For the considered cases, the Doppler-safe duration grows more slowly than the total visibility duration, or even decreases, as \(\theta_{\max}\) increases. Consequently, the fraction of the pass during which the uncompensated Doppler shift remains below \(\nu_{\rm th}\) decreases.

The figure also shows that the decrease is slower when the minimum elevation angle is smaller, i.e., when \(\theta_{\min}=10^\circ\). This is because a smaller \(\theta_{\min}\) includes a wider visibility interval in which, the normalized Doppler-safe duration varies more gradually with \(\theta_{\max}\).
In contrast, when \(\theta_{\min}=30^\circ\), the considered visibility interval is shorter and more sensitive to changes in the maximum elevation angle.
Furthermore, the Doppler-safe probability is higher for larger Doppler thresholds because a larger $\nu_{\rm th}$  allows a larger amount of uncompensated Doppler shift to be tolerated, thereby increasing the portion of the pass that lies in the Doppler-safe region. Similarly, increasing \(\theta_{\min}\) from \(10^\circ\) to \(30^\circ\) removes part of the low-elevation region where the Doppler magnitude is larger, and therefore increases the Doppler-safe probability. Finally, for the case \(\theta_{\min}=30^\circ\) and \(\nu_{\rm th}=1.5~\mathrm{MHz}\), the
probability is initially equal to one. This means that, for smaller values
of \(\theta_{\max}\), the Doppler magnitude at \(\theta_{\min}\) is already
below the tolerable threshold, and hence the entire visibility interval is
Doppler-safe. As \(\theta_{\max}\) increases further, this condition no
longer holds, and the Doppler-safe probability starts to decrease.

\subsection{Summary and Design Insights}

The analytical and numerical results presented in the previous subsections provide several design insights into the severity of Doppler-induced ICI and the need for Doppler compensation. The main observations can be summarized as follows:
\begin{itemize}
    \item Higher carrier frequencies and smaller subcarrier spacings increase the need for Doppler compensation. In multi-band systems, users with less favorable Doppler geometries could therefore be assigned to lower frequency bands.

    \item Lower orbital altitudes and larger inclination angles generally increase the Doppler magnitude and the need for compensation.

    \item Increasing $\theta_{\min}$ increases the Doppler-safe  probability. When multiple satellites are visible, appropriate satellite selection and handover can therefore reduce the need  for Doppler compensation by avoiding low-elevation portions  of satellite passes.

    \item The sensitivity of the Doppler-safe probability to $\theta_{\max}$ increases with $\theta_{\min}$. A sufficiently large Doppler threshold can make the entire visibility interval Doppler-safe.
\end{itemize}

\vspace{-2mm}

\section{Doppler Estimation Update Interval}
\label{sec:update_interval}

Outside the Doppler-safe region, compensation is required,
but the Doppler estimate need not be continuously updated.
Interpreting the tolerable Doppler threshold $\nu_{\mathrm{th}}$
as a residual Doppler constraint, a sufficient condition for
satisfying the SINR requirement is
\begin{equation}
  |\nu(t)-\hat{\nu}(t)| \leq \nu_{\rm th},
\end{equation}
 where $\hat{\nu}(t)$ denotes the Doppler estimate used for 
compensation at time $t$. This allows us to characterize how frequently the Doppler shift should be estimated and updated.

Let \(t_i\) denote the time instant at which the \(i\)-th Doppler estimate is obtained. Assuming that the Doppler estimate is accurate at the update instant, i.e.,
  $\hat{\nu}(t_i)=\nu(t_i)$, if this estimate is kept fixed until the next update, then we have
\begin{equation}
  \hat{\nu}(t)=\nu(t_i),~~t\in[t_i,t_i+T_{\rm upd}],
\end{equation}
where $T_{\rm upd}$ indicates the Doppler shift estimation update interval. 
To guarantee that the SINR constraint remains satisfied throughout the update interval under the adopted lower bound analysis, we impose
\begin{equation}
  |\nu(t)-\nu(t_i)| \leq \nu_{\rm th},
  \qquad t\in[t_i,t_i+T_{\rm upd}].
\end{equation}
 To derive an approximate Doppler estimation update interval, we re-write the Doppler shift expression in \eqref{eq:doppler_varphi} as 
\begin{equation}
  \nu(t)
  = - 
  \frac{f_c}{c}
  \frac{
  R_E R_S \omega \cos(\varphi_{\min})\sin u(t)
  }{
  R(t)
  },
\end{equation}
where $R(t)$ is the slant range given in \eqref{eq:slant_range}.
Differentiating \(\nu(t)\) with respect to time gives the Doppler rate
\begin{align}
\label{eq:rate_doppler}
  \dot{\nu}(t)
  =- \frac{f_c}{c}
 g \omega^2 
  \left(
  \frac{\cos u(t)}{R(t)}
  -
  \frac{
  g\sin^2 u(t)
  }{
  R^3(t)
  }
  \right),
\end{align}
where $g \triangleq R_E R_S \cos(\varphi_{\min})$.
The Doppler variation over one update interval can be
written as
\begin{equation}
  \nu(t_i+\tau)-\nu(t_i)
  =
  \int_{t_i}^{t_i+\tau}\dot{\nu}(t)\,dt,
  \qquad 0\leq \tau \leq T_{\rm upd}.
\end{equation}
Therefore, to keep the residual Doppler below the
tolerable threshold, we require
\begin{equation}
  \left|
  \int_{t_i}^{t_i+\tau}\dot{\nu}(t)\,dt
  \right|
  \leq
  \nu_{\rm th},
  \qquad 0\leq \tau \leq T_{\rm upd}.
\end{equation}
To obtain a simple update interval condition, we define the maximum Doppler rate magnitude over the whole pass as 
\begin{equation}
  D_{\max}
  \triangleq
  \max_{t\in\mathcal{T}_{\rm vis}} |\dot{\nu}(t)|,
\end{equation}
where \(\mathcal{T}_{\rm vis}\) denotes the visibility interval. Then,
\begin{equation}
  \left|
  \int_{t_i}^{t_i+\tau}\dot{\nu}(t)\,dt
  \right|
  \leq
  \int_{t_i}^{t_i+\tau} |\dot{\nu}(t)|\,dt
  \leq
  D_{\max}\tau,
\end{equation}
where the first inequality follows from the triangle inequality for
integrals, and the second inequality follows from the fact that
\(|\dot{\nu}(t)|\leq D_{\max}\) for all \(t\in\mathcal{T}_{\rm vis}\). Hence, the residual Doppler constraint is guaranteed for all
\(0\leq \tau\leq T_{\rm upd}\) if
\begin{equation}
\label{eq:update_interval}
  T_{\rm upd}
 = 
  \frac{\nu_{\rm th}}{D_{\max}}.
\end{equation}
This update interval is conservative because it uses the maximum Doppler rate magnitude over the entire visibility interval. Nevertheless, it ensures that the residual Doppler remains below the required threshold throughout the whole update interval.

To find a closed-form expression for $D_{\max}$, let $a \triangleq R_E^2+R_S^2$ and $\chi \triangleq \cos(u(t))$. Since the signed Doppler shift is monotonically decreasing
with time over the visibility interval, we have
$\dot{\nu}(t)\leq 0$. The Doppler rate magnitude
can be expressed using  \eqref{eq:rate_doppler} as 
\begin{align}
\label{eq:Doppler_rate_magnitude}
  |\dot{\nu}(t)|
  &=  \frac{f_c}{c} g \omega^2 \left( \frac{\chi}{\sqrt{a-2g\chi}}
-
\frac{g(1-\chi^2)}{(a-2g\chi)^{3/2}}\right)  \nonumber \\
& = \frac{f_c}{c} g \omega^2 \left (\frac{a\chi-g\chi^2-g}
{(a-2g\chi)^{3/2}} \right).
\end{align}
Setting $F(\chi) = \frac{a\chi-g\chi^2-g}
{(a-2g\chi)^{3/2}}$ and differentiating $F(\chi)$ with respect to $\chi$ results in 
\begin{equation}
\frac{dF(\chi)}{d\chi}
=
\frac{
g^2\chi^2-ag\chi+a^2-3g^2
}
{(a-2g\chi)^{5/2}}.
\end{equation}
The denominator is positive over the visibility interval because $(a-2g\chi)^{5/2} = R(t)^5$ and we have $R(t) \geq 0$. Let the numerator
be $G(\chi)=g^2\chi^2-ag\chi+a^2-3g^2$.
Then,
\begin{equation}
\frac{dG(\chi)}{d\chi}=2g^2\chi-ag \overset{(a)}{\leq} g(2g - a) \overset{(b)}{<}0,
\end{equation}
where (a)  comes from $\chi \leq 1$ and $(b)$ is because $a > 2g$. Therefore, $G(\chi)$ is decreasing with respect to $\chi$ and its minimum is attained when $\chi = 1$ for which
\begin{equation}
    G(1) = a^2 - ag - 2g^2 = (a - 2g)(a+g) > 0.
\end{equation}
Hence, $\frac{dF(\chi)}{d\chi} > 0 $ which implies that $F(\chi)$ is monotonically increasing with respect to $\chi$. Therefore, the maximum Doppler rate magnitude is obtained when $\chi$ takes its maximum value, i.e., at $\chi = 1$ corresponding to $u(t)=0$. Substituting $\chi=1$ into \eqref{eq:Doppler_rate_magnitude},
we obtain 
\begin{equation}
D_{\max}
=
\frac{f_c}{c}
\frac{
R_E R_S \cos(\varphi_{\min})\omega^2
}
{
\sqrt{
R_E^2+R_S^2-2R_E R_S\cos(\varphi_{\min})
}
}.
\end{equation}
Substituting this expression into \eqref{eq:update_interval}, a closed-form sufficient update
interval is given by
\begin{equation}
\label{eq:update_interval_closed_form}
T_{\rm upd}
= 
\frac{
c\nu_{\rm th}
\sqrt{
R_E^2+R_S^2-2R_E R_S\cos(\varphi_{\min})}}{
f_c R_E R_S \cos(\varphi_{\min})\omega^2}.
\end{equation}

The expression in \eqref{eq:update_interval_closed_form} shows how the system and orbital parameters affect the Doppler estimation update interval. Increasing the carrier
frequency \(f_c\) decreases the update interval because the Doppler rate scales linearly with \(f_c\). In contrast, increasing the subcarrier spacing \(\Delta f\) increases the tolerable residual Doppler threshold \(\nu_{\rm th}\), and therefore allows a longer update interval. A larger SINR threshold \(\xi\) has the opposite effect, since it reduces \(\nu_{\rm th}\) and requires more frequent Doppler updates. The orbital parameters also affect the update interval through \(R_S\), \(\omega\), and \(\varphi_{\min}\).
In general, increasing the satellite altitude reduces the  angular velocity and increases the closest-approach slant range,
which decreases \(D_{\max}\) and hence increases the allowable update
interval. On the other hand, increasing the inclination angle increases the angular velocity for \(\psi\in[0^\circ,90^\circ]\), which increases \(D_{\max}\) and reduces the update interval. 
Finally, a larger maximum elevation angle decreases \(\varphi_{\min}\), which increases \(\cos(\varphi_{\min})\) and reduces the closest-approach slant range. This makes the LoS direction vary more rapidly near the closest-approach point, thereby increasing the maximum Doppler rate \(D_{\max}\). Hence, passes with larger maximum elevation angles generally require shorter Doppler estimation update intervals.

\begin{figure}[t]
    \centering
    \includegraphics[width=0.97\linewidth]{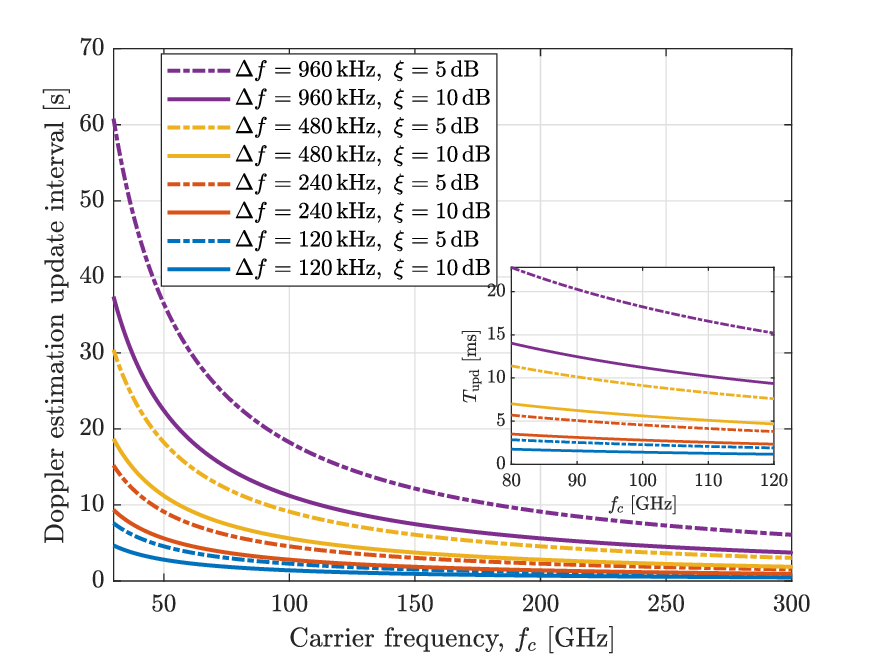}
    \caption{Doppler shift update interval versus carrier frequency for
different subcarrier spacings and SINR thresholds.}
\label{fig:update_interval}
\vspace{-4mm}
\end{figure}

Fig.~\ref{fig:update_interval} shows the Doppler estimation 
update interval in \eqref{eq:update_interval_closed_form} 
versus the carrier frequency, using the same setup as in 
Figs.~\ref{fig:elev_boundary} and \ref{fig:doppler_safe} 
and the high-SNR Doppler threshold in \eqref{eq:doppler-thr-inf}. 
Higher carrier frequencies require more frequent updates 
due to faster Doppler variations. Similarly, smaller 
subcarrier spacings and more stringent SINR requirements 
reduce the tolerance to residual Doppler, necessitating 
more frequent updates.
Nevertheless, relatively infrequent Doppler updates are 
sufficient in the high-SNR regime. For example, at around 
\(f_c=100\)\,GHz, the update interval ranges from \(1.4\)\,s 
for \(\Delta f=120\)\,kHz and \(\xi=10\)\,dB to \(18\)\,s 
for \(\Delta f=960\)\,kHz and \(\xi=5\)\,dB. Considering 
a \(10\)\,ms radio frame duration, the same Doppler estimate 
can thus be retained over many radio frames, even under 
stringent SINR requirements.

\section{Constellation Design for Doppler-Safe Operation}
\label{sec:constellation_design}

The analysis in Section~\ref{sec:Doppler-safe-prob} characterizes the portion of an individual satellite pass over which Doppler compensation can be safely omitted. A practical question is whether a satellite constellation can be designed so that whenever one satellite leaves its Doppler-safe region, another has already entered its Doppler-safe region. In this case, by handing over the communication link between satellites, continuous operation without Doppler compensation can in principle be maintained.

To investigate this possibility analytically, we consider a constellation consisting of $P$ circular orbital planes belonging to the same orbital shell. The orbital planes are assumed to have the same altitude $h$, inclination angle $\psi$, and number of satellites $N_{\rm sat}$ per plane, with the satellites uniformly spaced within each plane. Consequently, the orbital radius $R_S$ and the relative angular velocity $\omega$ are common to all planes. However, the pass geometry for a given ground user can differ across orbital planes. In particular, we denote the maximum elevation angle associated with plane $p$ by $\theta_{\max,p}$ and the corresponding boundary of its Doppler-safe region by $\theta_{\nu,p}$.

For a satellite in orbital plane $p$, the Doppler-safe region is given by
$\theta\in[\theta_{\nu,p},\theta_{\max,p}]$. Hence, on a complete pass, the satellite enters the Doppler-safe region on the approaching side when $\theta=\theta_{\nu,p}$, reaches $\theta_{\max,p}$ at the closest approach, and leaves the Doppler-safe region on the receding side when its elevation angle decreases again to $\theta_{\nu,p}$. From \eqref{eq:T_theta}, the corresponding Doppler-safe duration is
\begin{equation}
T_{{\rm safe},p}
=
\frac{2}{\omega}
\cos^{-1}\!\left(
\frac{\cos\!\left(\varphi(\theta_{\nu,p})\right)}
{\cos\!\left(\varphi(\theta_{\max,p})\right)}
\right).
\label{eq:T_safe_plane}
\end{equation}
Since each orbital plane contains $N_{\rm sat}$ uniformly spaced satellites, the angular separation between two consecutive satellites in the same plane is $2\pi/N_{\rm sat}$. Therefore, the time separation between their corresponding passes over the user is
\begin{equation}
T_{\rm sep}
=
\frac{2\pi}{N_{\rm sat}\omega}.
\label{eq:T_sep_constellation}
\end{equation}

The presence of multiple orbital planes provides additional opportunities for maintaining Doppler-safe operation. In particular, during the interval between two consecutive satellites in one orbital plane, satellites in other orbital planes may enter their respective Doppler-safe regions and take over the communication link. To obtain a tractable condition, we assume that the relative phasing of the orbital planes is designed such that the Doppler-safe intervals provided by different planes exhibit negligible overlap.  Under this condition, the total Doppler-safe time available within one interval of duration $T_{\rm sep}$ is
$\sum_{p=1}^{P}T_{{\rm safe},p}$.
Therefore, continuous Doppler-safe operation is possible if
\begin{equation}
\sum_{p=1}^{P}T_{{\rm safe},p}
\geq
T_{\rm sep}.
\label{eq:multi_plane_safe_condition}
\end{equation}
Substituting \eqref{eq:T_safe_plane} and \eqref{eq:T_sep_constellation} into \eqref{eq:multi_plane_safe_condition}, we obtain a lower bound on the number of satellites per orbital plane as 
\begin{equation}
N_{\rm sat}
\geq
\frac{\pi}{
\displaystyle
\sum_{p=1}^{P}
\cos^{-1}\!\left(
\dfrac{\cos\!\left(\varphi(\theta_{\nu,p})\right)}
{\cos\!\left(\varphi(\theta_{\max,p})\right)}
\right)
}.
\label{eq:min_satellites_multiplane}
\end{equation}
Since $N_{\rm sat}$ must be an integer, the corresponding minimum number of satellites per orbital plane is
\begin{equation}
N_{\mathrm{sat}}^{\min}
=
\Bigg\lceil
\frac{\pi}{
\sum_{p=1}^{P}
\cos^{-1}\!\left(
\frac{\cos(\varphi(\theta_{\nu,p}))}
{\cos(\varphi(\theta_{\max,p}))}
\right)}
\Bigg\rceil .
\label{eq:min_satellites_safe_integer}
\end{equation}
The result in \eqref{eq:min_satellites_safe_integer} establishes a connection between the Doppler tolerance of the OFDM system, the geometry of the different orbital planes, and the satellite density required for continuous Doppler-safe operation. A larger Doppler-safe duration in any orbital plane increases its contribution to the denominator of \eqref{eq:min_satellites_safe_integer}, thereby reducing the required number of satellites per plane. 

\begin{figure}[t]
    \centering
    \includegraphics[width=0.97\linewidth]{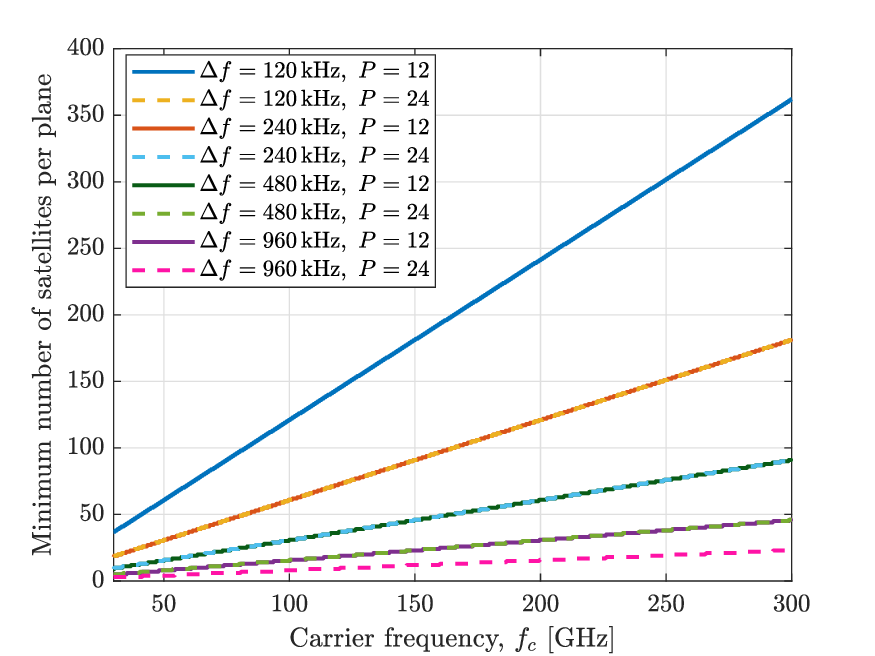}
    \caption{Minimum number of required satellites per orbital plane versus carrier frequency for different subcarrier spacings and plane numbers.}
\label{fig:sat_number}
\vspace{-4mm}
\end{figure}

Fig.~\ref{fig:sat_number} shows the minimum number of  satellites required per orbital plane, as given by \eqref{eq:min_satellites_safe_integer},  versus the carrier frequency for different subcarrier 
spacings and numbers of orbital planes. The SINR threshold is fixed at $\xi=5$ dB, while the remaining system and orbital parameters are the same as those used for Fig.~\ref{fig:update_interval}. For illustrative purposes, we consider the identical-pass-geometry case with $\theta_{\max,p}=\theta_{\max}=90^\circ$, $\forall p$, which allows the impact of the number of orbital planes to be isolated from differences in pass geometry across planes. As expected, the required number of satellites increases with carrier frequency, since a higher carrier frequency produces a larger Doppler shift, thereby shortening the Doppler-safe duration of each satellite pass. Similarly, reducing the subcarrier spacing increases the required number of satellites because it reduces the tolerable Doppler threshold, thereby reducing the Doppler-safe duration. Interestingly, halving the subcarrier spacing while doubling the number of orbital planes results in the same required number of satellites per plane over the considered range. The Doppler-safe duration is approximately proportional to the tolerable Doppler threshold, which in the high-SNR regime is proportional to the subcarrier spacing. Moreover, under the considered identical-pass-geometry setup, the Doppler-safe duration is the same for all orbital planes, so the total Doppler-safe duration available from the constellation scales linearly with the number of orbital planes. Consequently, the required satellite density is primarily governed by the product $P\Delta f$ in the considered operating regime.

The results also provide a practical indication of the constellation scale required for Doppler-safe operation. For example, at \(f_c=80\)\,GHz with \(\Delta f=240\)\,kHz and \(P=12\), approximately \(49\) satellites per plane are required, corresponding to \(588\) satellites in total. This is comparable in scale to the OneWeb constellation, which comprises more than \(600\) satellites across \(12\) orbital planes, although OneWeb operates at lower carrier frequencies and is used here only as a constellation-scale reference. At higher frequencies, however, the required number of satellites increases rapidly unless the subcarrier spacing is increased, potentially beyond the \(960\)\,kHz maximum currently specified for NR operation in FR2-2 \cite{3GPPRel17}.

It is important to note that the required number of satellites per orbital plane may be larger than \(N_{\rm sat}^{\min}\) in \eqref{eq:min_satellites_safe_integer} if the Doppler-safe intervals of duration \(T_{{\rm safe},p}\) associated with different orbital planes overlap in time. In this case, part of the sum \(\sum_{p=1}^{P}T_{{\rm safe},p}\) in \eqref{eq:multi_plane_safe_condition} corresponds to simultaneous Doppler-safe operation in multiple planes and therefore does not contribute to reducing the uncovered portion of the interval \(T_{\rm sep}\). Hence, the relative phasing of satellites across different orbital planes can be an important constellation design parameter for enabling continuous Doppler-safe operation or, more generally, maximizing the total Doppler-safe duration. In particular, the satellites can be phased such that their Doppler-safe intervals are distributed as uniformly as possible over \(T_{\rm sep}\), thereby reducing temporal overlap and increasing the time during which at least one Doppler-safe satellite is available. 

\begin{table*}[t]
\centering
\caption{Summary of the parameter impacts on Doppler-related performance, Doppler update interval, and the minimum required number of satellites per orbital plane.}
\label{tab:design_insights}
\fontsize{8.5pt}{10pt}\selectfont
\setlength{\tabcolsep}{4pt}
\begin{tabular}{c|c|c|c|c|c}
\hline
Increased parameter & Doppler magnitude & \(\theta_\nu\) &
Doppler-safe probability & \(T_{\rm upd}\) & \(N_{\rm sat}^{\min}\) \\
\hline
Carrier frequency (\(f_c\)) 
& Increases & Increases & Decreases & Decreases & Increases \\

Subcarrier spacing (\(\Delta f\)) 
& No direct effect & Decreases & Increases & Increases & Decreases \\

SINR threshold (\(\xi\)) 
& No direct effect & Increases & Decreases & Decreases & Increases \\

Satellite altitude (\(h\)) 
& Decreases & Decreases & Increases & Increases & Decreases \\

Inclination angle (\(\psi\)) 
& Increases & Increases & Decreases & Decreases & Increases \\

Minimum elevation angle (\(\theta_{\min}\)) 
& No direct effect & No direct effect & Increases & No direct effect & No direct effect \\

Maximum elevation angle (\(\theta_{\max}\)) 
& Increases & Generally increases & Generally decreases & Decreases & Generally decreases \\
\hline
\end{tabular}
\end{table*}

Considering the findings throughout this paper, Table~\ref{tab:design_insights} summarizes the main impacts of the considered system, orbital, and pass-geometry parameters on Doppler-related performance, the Doppler estimation update interval, and the minimum required number of satellites per orbital plane.

\section{Concluding Remarks}
\label{sec:conclusion}
This paper developed an analytical framework for determining Doppler compensation requirements in OFDM-based LEO satellite communications. By deriving a tolerable Doppler threshold for a target SINR and relating it to the satellite pass geometry, we identified the portion of a satellite pass over which compensation can be safely omitted. When compensation is required, we obtained a closed-form sufficient interval for updating the Doppler estimate. We further extended the analysis to constellation design by deriving a lower bound on the number of satellites per orbital plane required for continuous Doppler-safe operation through inter-satellite handovers. 

The proposed framework provides insights into how system, orbital, and pass-geometry parameters influence Doppler compensation requirements and constellation design, facilitating more resource-efficient LEO satellite communications. However, the fact that certain parameter choices, such as lower carrier 
frequencies and larger subcarrier spacings, reduce the need 
for Doppler compensation does not imply that they are 
inherently preferable. Similarly, the higher Doppler-safe 
probability associated with smaller maximum elevation angles 
does not necessarily imply more favorable communication 
conditions, as such passes have shorter visibility durations 
and larger slant ranges.  System and constellation design must 
also account for other considerations, such as path-loss, 
link availability, beam management, and the tradeoff between 
Doppler-induced ICI and multipath-induced 
ISI/ICI.

\appendices

\section{Proof of Lemma~\ref{lem1}}
\label{app:proof_lemma1}
The SINR on subcarrier $n$ is given by
\begin{equation}
\label{eq:SINR_proof}
\gamma_n =
\frac{p\beta \mathrm{sinc}^2(\nu T_s)}
{p\beta
\sum_{\substack{m=0\\m\neq n}}^{N-1}
\mathrm{sinc}^2(\nu T_s+(m-n))
+\sigma^2}.
\end{equation}
Since $\mathrm{sinc}^2(x)\geq 0$ and the finite set of $N-1$ interfering subcarriers is a subset of the corresponding infinite index set, we have
\begin{equation}
\label{eq:sum_inequality}
\sum_{\substack{m=0\\m\neq n}}^{N-1}
\mathrm{sinc}^2(\nu T_s+(m-n))
\leq
\sum_{\substack{k\in\mathbb{Z}\\k\neq 0}}
\mathrm{sinc}^2(\nu T_s+k).
\end{equation}
Using the sinc-function definition, we have
\begin{equation}
\mathrm{sinc}(\nu T_s+k)
=
\frac{\sin(\pi(\nu T_s+k))}
{\pi(\nu T_s+k)}
=
\frac{(-1)^k\sin(\pi\nu T_s)}
{\pi(\nu T_s+k)}.
\end{equation}
Then, the infinite sum on the right-hand side of \eqref{eq:sum_inequality}, including $k = 0$, can be evaluated as follows:
\begin{equation}
\label{eq:sinc2}
\sum_{k\in\mathbb{Z}}
\mathrm{sinc}^2(\nu T_s+k)
=
\frac{\sin^2(\pi\nu T_s)}{\pi^2}
\sum_{k\in\mathbb{Z}}
\frac{1}{(\nu T_s+k)^2}.
\end{equation}
Using the Mittag-Leffler expansion of $\pi\cot(\pi x)$ for $x\notin\mathbb{Z}$, namely,
\begin{equation}
\label{eq:Mittag-Leffler}
\pi\cot(\pi x)
=
\sum_{k\in\mathbb{Z}}
\frac{1}{x+k},
\end{equation}
and differentiating both sides of \eqref{eq:Mittag-Leffler} with respect to $x$, we obtain
\begin{equation}
\label{eq:identity}
\sum_{k\in\mathbb{Z}}
\frac{1}{(x+k)^2}
=
\frac{\pi^2}{\sin^2(\pi x)}.
\end{equation}
Applying the identity in \eqref{eq:identity} to \eqref{eq:sinc2}, we arrive at
\begin{equation}
\sum_{k\in\mathbb{Z}}
\mathrm{sinc}^2(\nu T_s+k)
=
1,
\end{equation}
from which it follows that
\begin{equation}
\label{eq:sinc_summation}
\sum_{\substack{k\in\mathbb{Z}\\k\neq 0}}
\mathrm{sinc}^2(\nu T_s+k)
=
1-\mathrm{sinc}^2(\nu T_s).
\end{equation}
Combining the inequality in \eqref{eq:sum_inequality} with \eqref{eq:sinc_summation}, we obtain
\begin{equation*}
\sum_{\substack{m=0\\m\neq n}}^{N-1}
\mathrm{sinc}^2(\nu T_s+(m-n))
\leq
1-\mathrm{sinc}^2(\nu T_s).
\end{equation*}
Therefore, the interference term obtained using the infinite sum is no smaller than the exact finite-$N$ interference term. Substituting this upper bound on the interference into \eqref{eq:SINR_proof} yields 
\begin{equation}
\gamma_n \geq
\frac{p\beta \mathrm{sinc}^2(\nu T_s)}
{p\beta\left(1-\mathrm{sinc}^2(\nu T_s)\right)+\sigma^2},
\quad \forall n.
\end{equation}

Moreover, based on \eqref{eq:sum_inequality}, the difference between the infinite and finite sums is given by
\begin{equation}
\epsilon_{N,n}
=
\sum_{k=-\infty}^{-n-1}
\mathrm{sinc}^2(\nu T_s+k) +
\sum_{k=N-n}^{\infty}
\mathrm{sinc}^2(\nu T_s+k).
\end{equation}
Since $\mathrm{sinc}^2(\nu T_s+k)$ decays as $\mathcal{O}(1/k^2)$, both sums become smaller as $\min\{n,N-n\}$ increases. Hence, the bound becomes increasingly tight when $N$ is large and the considered subcarrier is sufficiently far from both band edges.

\section{Proof of Proposition~\ref{prop:doppler_elevation_monotonicity}}
\label{app:proof_proposition1}
From \eqref{eq:doppler_varphi}, the Doppler shift magnitude can be written as
\begin{align}
|\nu|
=
\frac{f_c}{c}
\frac{R_E R_S \omega \sqrt{\cos^2(\varphi_{\min})-\cos^2(\varphi)}}
{\sqrt{R_E^2+R_S^2-2R_E R_S \cos(\varphi)}}.
\end{align}
For notational brevity, we define $
C \triangleq \frac{f_c}{c} R_E R_S \omega$,   
$A \triangleq \cos^2(\varphi_{\min})$, 
and denote the slant range by $R(\varphi)$ to indicate that it is a function of $\varphi$.
Then,
\begin{align}
|\nu| = C \frac{\sqrt{A-\cos^2(\varphi)}}{R(\varphi)}.
\end{align}
Differentiating $|\nu|$ with respect to $\varphi$ gives
\begin{small}
\begin{align}
\label{eq:doppler_derivative}
&\frac{d|\nu|}{d\varphi}
=  \nonumber \\
& C \sin(\varphi)
\left(
\frac{\cos(\varphi)}
{R(\varphi)\sqrt{A-\cos^2(\varphi)}}
-
\frac{R_E R_S \sqrt{A-\cos^2(\varphi)}}
{R^3(\varphi)} 
\right) = \nonumber \\
& \frac{C \sin(\varphi)}
{R^3(\varphi)\sqrt{A-\cos^2(\varphi)}}
\Big(
\cos(\varphi)R^2(\varphi)
-
R_E R_S \left(A-\cos^2(\varphi)\right)
\Big).
\end{align}
\end{small}Noting that $R^2(\varphi) = R_E^2 + R_S^2 - 2 R_E R_S \cos(\varphi)$, we can Rewrite the term inside the big brackets in the last line of \eqref{eq:doppler_derivative} as   
\begin{align}
&\cos(\varphi)R^2(\varphi)
-
R_E R_S \left(A-\cos^2(\varphi)\right) \nonumber \\
&\quad =
(R_E^2+R_S^2)\cos(\varphi)
-
R_E R_S \left(\cos^2(\varphi)+A\right).
\end{align}
Now let $q \triangleq \cos(\varphi)$ and $r \triangleq R_E/R_S$.
Then the above expression can be rewritten as
\begin{align}
&(R_E^2+R_S^2)\cos(\varphi)
-
R_E R_S \left(\cos^2(\varphi)+A\right) \nonumber \\
&\quad =
R_E R_S
\left(
\left(r+\frac{1}{r}\right)q-q^2-A
\right).
\end{align}
Defining $f(q) \triangleq \left(r+\frac{1}{r}\right)q-q^2-A$, its derivative is $\frac{d f(q)}{d q}=r+\frac{1}{r}-2q$.
Since $r^2 + 1 - 2r = (r - 1)^2 \geq 0$ and $q\in[0,1]$, we have $\frac{d f(q)}{d q}\ge r+\frac{1}{r}-2 \ge 0$.
Hence, $f(q)$ is increasing in $q$.
Over the visibility interval, we have 
$q=\cos(\varphi)\in \left[\frac{R_E}{R_S},\cos(\varphi_{\min})\right]$.
Therefore,
\begin{align}
f(q)
&\ge f\left(\frac{R_E}{R_S}\right) =
1-A \ge 0,
\end{align}
since  $A=\cos^2(\varphi_{\min})\le 1$. Hence,
\begin{align}
(R_E^2+R_S^2)\cos(\varphi)
-
R_E R_S \left(\cos^2(\varphi)+A\right)
\ge 0.
\end{align}
As $\sin(\varphi)\ge 0$ over the visibility interval and the denominator in \eqref{eq:doppler_derivative} is strictly positive, it follows that
\begin{align}
\frac{d|\nu|}{d\varphi}\ge 0.
\end{align}
So, the Doppler shift magnitude is monotonically increasing with respect to $\varphi$.

Next, differentiating $\varphi(\theta)$ in \eqref{eq:varphi-theta_relationship} with respect to $\theta$ yields
\begin{align}
\frac{d\varphi(\theta)}{d\theta}
=
\frac{\frac{R_E}{R_S}\sin(\theta)}
{\sqrt{1-\left(\frac{R_E}{R_S}\cos(\theta)\right)^2}}
-1.
\end{align}
To determine the sign of $\frac{d\varphi(\theta)}{d\theta}$, note that 
\begin{align}
&\left(\frac{R_E}{R_S}\right)^2
\left(\sin^2(\theta)+\cos^2(\theta)\right) < 1 \Rightarrow \nonumber \\
&\left(\frac{R_E}{R_S}\right)^2\sin^2(\theta)
<
1-\left(\frac{R_E}{R_S}\right)^2\cos^2(\theta), 
\end{align}
which implies
\begin{align}
\frac{d\varphi(\theta)}{d\theta}<0.
\end{align}
Hence, $\varphi$ is monotonically decreasing with respect to $\theta$. Finally, by the chain rule, we conclude that 
\begin{align}
\frac{d|\nu|}{d\theta}
=
\frac{d|\nu|}{d\varphi}
\frac{d\varphi}{d\theta} \le 0
\end{align}
Therefore, the Doppler shift magnitude is monotonically decreasing with respect to the elevation angle $\theta$ over the visibility interval.
\vspace{-5mm}

\bibliographystyle{IEEEtran}
\bibliography{refs} 
\end{document}